\documentclass[11pt]{article}
\usepackage[margin=1in]{geometry}
\usepackage{times}
\usepackage{authblk}
\usepackage[T1]{fontenc}
\usepackage{microtype}
\usepackage{graphicx}
\usepackage{booktabs}
\usepackage{tabularx}
\usepackage{amsmath,amssymb}
\usepackage{siunitx}
\usepackage{algorithm}
\usepackage[noend]{algpseudocode}
\usepackage{tikz}
\usepackage{xcolor}
\usetikzlibrary{positioning,arrows.meta,fit,calc}
\usepackage[hidelinks]{hyperref}
\usepackage[capitalise,nameinlink]{cleveref}

\newcommand{\slim}{s_{\mathrm{lim}}}

\usepackage{colortbl}
\definecolor{hdr}{HTML}{EEF1F5}
\definecolor{ours}{HTML}{E3EDFA}
\usepackage{caption}
\newcolumntype{C}[1]{>{\centering\arraybackslash}m{#1}}

\newcolumntype{Y}{>{\centering\arraybackslash}X}

\newcommand{\rowline}{\arrayrulecolor{black!28}\specialrule{0.3pt}{2.5pt}{2.5pt}\arrayrulecolor{black}}
\begin{document}

\title{Chip Design by Conversation:\\A \SI{125}{mm^2} NPU Array from RTL to Layout}

\author{Shaohua Dong}
\date{}

\maketitle

\vspace{-1.5em}
\begin{center}
\includegraphics[width=\textwidth]{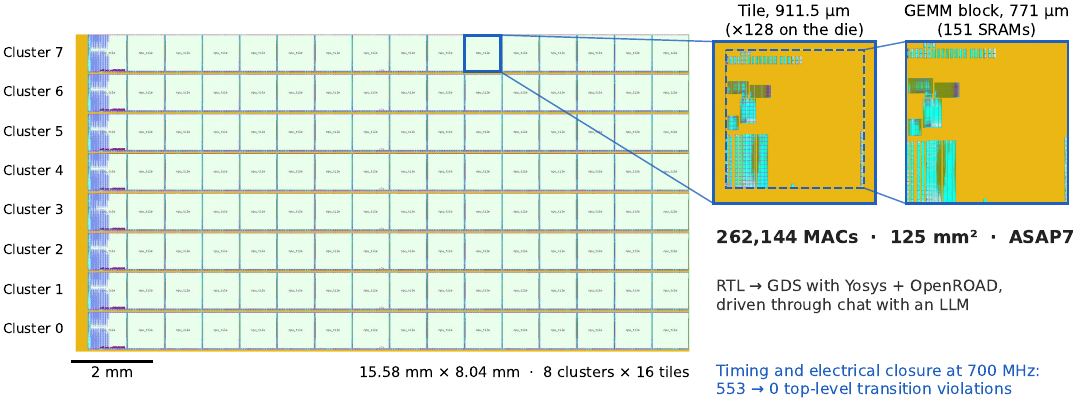}
\captionof{figure}{The final layout, produced by a non-expert working only through chat with an LLM, using only open-source tools. Left: the \SI{15.58}{mm} $\times$ \SI{8.04}{mm} ASAP7 die, 8 clusters of 16 tiles. The column at the left and the channels between rows hold the top-level logic, clock tree, and inter-cluster routing, where the last 553 violations were closed. Right: one tile and the GEMM block inside it (KLayout renders of the final GDS).}
\label{fig:die}
\end{center}

\begin{abstract}
We report a chip implementation carried out by a person with no chip-design background, working only through chat with an LLM (Anthropic Claude Opus 5.5), using only open-source tools. The model wrote and verified the RTL of a transformer NPU and drove a four-level hierarchical implementation of its GEMM array from RTL to GDSII with Yosys and OpenROAD. The array has 262{,}144 MACs on a \SI{125}{mm^2} ASAP7 die and is built from 128 copies of one tile. The final layout meets setup at \SI{700}{MHz} in the slow and typical corners and hold in the fast corner, with zero top-level transition, capacitance, fanout, and router DRC violations under extracted parasitics. The hardest part was not generating the design but closing it. After timing closure, 553 max-transition violations remained at the top level. A first repair round left 347. A second, which combined driver upsizing with a full re-implementation, left 286, of which 271 had not violated in the previous round. Two incremental rounds that buffered only the measured violators then reduced the count to 7 and to 0. The result is closure at nominal corners, not tapeout readiness. Under a uniform on-chip-variation derate, top-level hold fails at about 0.4\%. We describe the guardrails that made LLM-written flow code safe to run at hours and hundreds of gigabytes per iteration, and list the checks that remain before tapeout. Code and GDS are available on \href{https://github.com/AnonymousR2021/chip-design-by-conversation}{\textcolor{blue!60!black}{GitHub}}.
\end{abstract}

\section{Introduction}

Large language models (LLMs) have moved quickly from writing small Verilog modules to participating in entire chip projects. Benchmarks such as VerilogEval~\cite{liu2023verilogeval} and RTLLM~\cite{lu2023rtllm} measure RTL generation. Tool-feedback loops such as AutoChip~\cite{thakur2023autochip} repair generated code with compiler and simulator output. Domain-adapted models such as ChipNeMo~\cite{liu2023chipnemo} assist industrial design teams. Agents now take whole designs from specification to GDSII, including RISC-V cores on ASAP7 at around \SI{1.5}{GHz}~\cite{verkor2026dc,hsu2026rv32i} and, most recently, an LLM inference accelerator built by a multi-agent harness in 80 hours~\cite{verkor2026dc2}.

Generation, in other words, is no longer the bottleneck. Large designs fail at \emph{closure}, the long and expensive end-game in which every remaining timing, electrical, and physical violation must be driven to zero without breaking anything that already passes. The evidence that AI-assisted flows currently stop here is direct. OpenLayout and PDAgent-Bench, two 2026 frameworks that let LLM agents drive commercial place-and-route tools, close small and medium designs but leave residual DRC violations and incomplete timing closure on their largest benchmarks, and attribute the gap to missing ECO and DRC-fixing capability~\cite{li2026openlayout,li2026pdagent}. PostEDA-Bench finds that agents handle synthetic repair tasks far better than the residual violations of a real flow~\cite{liu2026posteda}, and IC-Atlas, which evaluates agents from specification to layout with post-layout timing and power analysis, reports that only 25\% of their final digital submissions qualify~\cite{yang2026icatlas}. A recent survey of agentic physical design names this kind of closure work among the open challenges~\cite{ghose2026agentic}.

This paper reports a large design that does close, carried out end to end through chat and released in full. We implemented the GEMM engine of a systolic neural processing unit (NPU)~\cite{kung1982systolic,jouppi2017tpu}, with 262{,}144 multiply-accumulate (MAC) units in eight clusters, from RTL to GDSII on the ASAP7 PDK~\cite{clark2016asap7} with Yosys~\cite{yosys} and OpenROAD~\cite{ajayi2019openroad,orfs}. An LLM (Anthropic Claude Opus 5.5) wrote the RTL, the flow and ECO scripts, and the analyses that chose each next step. The human operator had no chip-design background, ran the jobs on a shared university cluster, and interacted with the model only through chat (\cref{sec:overview,sec:agents}). By die area this is, to our knowledge, the largest design for which an LLM-driven flow with only open-source tools has reached zero timing and electrical-rule violations at the top level. The design is hierarchical and highly replicated. It has about 1.94 million unique logic cells and about 222 million when all copies are counted. Because every script that produced the layout is released together with checksums of every frozen database, the result can be inspected and reproduced rather than taken on trust.

The most useful lesson of the project concerns its last step. The final 553 violations were max-transition violations, mostly on short nets in the channels between hard macros. A round that upsized drivers and re-implemented the design from the post-CTS database did not shrink a fixed set of failing nets. Most of the violators it left were new. What converged was a sequence of incremental rounds that edited only the measured violators, with the final result released only when extraction showed every metric at zero. The same principle had already closed hold timing at the cluster level. For AI-driven flows, this suggests that the capability to make reliable next is not writing more code but repairing with restraint, under acceptance tests a machine can check. We ran each strategy once on one design, so we report this as an observation, not as a controlled comparison.

\paragraph{Contributions and observations.} The main contribution is the chip itself. The two observations come from its last step.
\begin{enumerate}
\item \textbf{An end-to-end, LLM-driven chip implementation at accelerator scale, released in full.} A non-expert working only through chat carried a \SI{125}{mm^2}, 262{,}144-MAC NPU array through a four-level open-source flow to timing closure at every level and electrical closure at the top level. The RTL, verification suite, flow and ECO scripts, and the provenance chain from RTL to GDS are public (\cref{sec:overview}).
\item \textbf{The last violations were not a fixed set.} We give a pin-level comparison of two consecutive top-level rounds, in which re-implementation removed most violators and created 271 new ones (\cref{sec:slew}).
\item \textbf{A repair that worked, and the rules that kept it safe.} We describe a do-no-harm incremental ECO that repairs only measured violators in small, extraction-verified rounds (\cref{sec:slew}). We measure how much margin the closed design has against on-chip variation and memory-model error (\cref{sec:eval}). We also list six guardrails for long-running LLM-written flow code, mostly enforced by scripts, and the failures they caught (\cref{sec:agents}).
\end{enumerate}

\section{Background and Related Work}
\label{sec:related}

\subsection{LLMs for hardware design}
RTL generation is the most studied application. VerilogEval evaluates LLM completions against HDLBits problems by simulation~\cite{liu2023verilogeval}, and RTLLM provides a specification-to-RTL benchmark of larger designs~\cite{lu2023rtllm}. AutoChip closes the loop with compiler and testbench feedback~\cite{thakur2023autochip}. ChipNeMo shows that domain-adaptive pretraining and fine-tuning improve LLM performance on industrial tasks including EDA script generation~\cite{liu2023chipnemo}. These works establish that LLMs can write correct hardware and tool code. They do not address implementation closure.

\subsection{Agents for EDA and physical design}
ChatEDA decomposes natural-language requests into tasks and generates scripts that drive an RTL-to-GDSII flow~\cite{he2024chateda}. ORFS-agent tunes OpenROAD-flow-scripts parameters with an LLM in the loop and outperforms Bayesian optimization in flow runs~\cite{ghose2025orfsagent}. AuDoPEDA goes further and lets a coding agent modify OpenROAD itself to improve QoR~\cite{audopeda2026}. A timing-analysis agent targets multi-corner, multi-mode timing debug~\cite{nainani2025timingagent}. OpenLayout and PDAgent-Bench let agents operate commercial place-and-route tools on designs up to about 1.48 million cells at 28\,nm. Both report that the largest designs are not fully closed~\cite{li2026openlayout,li2026pdagent}. Deng \emph{et al.} benchmark whether agents can complete RTL-to-GDS at all and find that low-level tool-interface mismatches, especially Tcl commands that depend on tool version or execution mode, are a major source of physical-design failures~\cite{deng2026rtl2gds}. PostEDA-Bench targets the ``last mile'' directly, evaluating agents on DRC repair and PPA convergence with OpenROAD and ASAP7. Agents do well on synthetic cases but much worse on residual post-flow violations and multi-objective trade-offs~\cite{liu2026posteda}. Earlier, reinforcement learning was applied to macro placement~\cite{mirhoseini2021alphachip}. Ghose \emph{et al.} survey this landscape and its open problems~\cite{ghose2026agentic}. These benchmarks measure agents across many small tasks. We complement them with one large design carried through closure, isolate the ECO technique that finished it, and independently confirm the tool-interface finding in our failure catalogue (\cref{tab:failures}).

\subsection{End-to-end AI-assisted chips}
Chip-Chat used conversational GPT-4 to write the full HDL of an 8-bit processor that was taped out on a SkyWater \SI{130}{nm} shuttle~\cite{blocklove2023chipchat}. QiMeng presents a hierarchical system for fully automated processor hardware and software design~\cite{zhang2025qimeng}. Design Conductor built several variants of an RV32I CPU from a 219-word requirements document in 12 hours, meeting timing at \SI{1.48}{GHz} on ASAP7~\cite{verkor2026dc}, and an independent study carried an RV32I core to a verified \SI{1.55}{GHz} GDS on ASAP7 with open-source EDA~\cite{hsu2026rv32i}. Design Conductor 2.0 extends the approach to an LLM inference accelerator with TurboQuant support, built by an updated multi-agent harness in 80 hours~\cite{verkor2026dc2}. It is the closest prior work in scope, though the accelerator is evaluated on an FPGA at a \SI{125}{MHz} target with an estimated ASIC area, and the GDSII shown is for a smaller AES core on ASAP7. AION takes a different route, letting an LLM agent extend the IHP SG13G2 standard-cell library while deterministic tools run the flow, and reports area and wirelength reductions on designs that include a Tiny Tapeout tile with clean signoff~\cite{quadri2026aion}. Industry reports similar work. OpenAI describes model-proposed RTL rewrites verified with commercial tools on its own inference chip and on AMD GPU IP~\cite{openai2026chip}. The report does not describe physical implementation. Compared with these, our work differs in who drives the flow (a non-expert through chat rather than an autonomous harness or an expert), in scale (a \SI{125}{mm^2} hierarchical array), and in focus (the closure end-game rather than generation). \Cref{tab:related} positions our work against these.

\begin{table}[htbp]
\centering
\caption{Positioning against AI-assisted and large open-flow implementations.}
\label{tab:related}
\footnotesize\setlength{\tabcolsep}{3pt}
\begin{tabularx}{\textwidth}{@{}C{0.17\textwidth}C{0.2\textwidth}C{0.14\textwidth}C{0.17\textwidth}Y@{}}
\toprule
\textbf{Work} & \textbf{Design} & \textbf{Technology} & \textbf{Human role} & \textbf{Physical outcome} \\
\midrule
Chip-Chat~\cite{blocklove2023chipchat} & 8-bit CPU & SKY130 & expert designer guides & taped out \\
\rowline
Design Conductor~\cite{verkor2026dc} & RV32I CPU & ASAP7 & 219-word specification & GDS at \SI{1.48}{GHz} \\
\rowline
Design Conductor 2.0~\cite{verkor2026dc2} & LLM inference accelerator & FPGA; 16FF area est. & autonomous multi-agent & \SI{125}{MHz} FPGA target; no accelerator GDS reported \\
\rowline
AION~\cite{quadri2026aion} & posit ALU, RISC-V, SHA-256 & IHP \SI{130}{nm} & agent extends cell library & taped out (Tiny Tapeout tile) \\
\rowline
Hsu~\cite{hsu2026rv32i} & RV32I CPU & ASAP7 & writes specification & verified GDS at \SI{1.55}{GHz} \\
\rowline
Basilisk~\cite{sauter2024basilisk,sauter2025basilisk} & RV64 SoC, \SI{34}{mm^2} & IHP \SI{130}{nm} & expert team (no LLM) & silicon, \SI{62}{MHz} measured \\
\rowline
OpenLayout / PDAgent~\cite{li2026openlayout,li2026pdagent} & up to 1.48\,M cells & 28\,nm & agent framework & largest designs not fully closed \\
\midrule
\textbf{This work} & \textbf{262k-MAC NPU array, \SI{125}{mm^2} (128 identical tiles)} & \textbf{ASAP7} & \textbf{non-expert operator} & \textbf{top-level timing/electrical closure at \SI{700}{MHz}} \\
\bottomrule
\end{tabularx}
\end{table}

\subsection{Engineering change orders}
Commercial signoff tools provide physically aware ECO flows that insert and resize cells with minimal placement disturbance and route the changes incrementally. The principle of minimal, local change is therefore established practice in industry. Our contribution is narrower. It is an implementation of this principle on the open-source stack, and a pin-level record of how the residual violators changed from round to round.

\subsection{Large designs on open-source flows}
OpenROAD integrates placement, clock-tree synthesis, global and detailed routing~\cite{kahng2021tritonroute}, parasitic extraction (OpenRCX), and timing (OpenSTA~\cite{opensta}) around one database~\cite{ajayi2019openroad}, and serves as the basis of the DATC Robust Design Flow~\cite{kahng2022datc}. Sauter \emph{et al.} pushed the open stack to a multi-million-gate, Linux-booting RV64 SoC in IHP \SI{130}{nm}, a \SI{34}{mm^2} die measured in silicon at \SI{62}{MHz}~\cite{sauter2024basilisk,sauter2025basilisk}. Our layout is about 3.7 times larger and at a 7\,nm-class node, where interconnect RC dominates and closure is governed by long nets between hard macros. Unlike Basilisk, it has not been fabricated.

\section{From RTL to a Frozen Hierarchy}
\label{sec:overview}
\label{sec:rtl}
\label{sec:phys}

This section summarizes how the design reached the point where closure became the problem. Implementation details are in \cref{app:impl}.

\subsection{Division of labour}
All RTL, flow and ECO Tcl, and analysis scripts were written by an LLM (Anthropic Claude Opus 5.5) through a chat interface with a code-execution workspace, where it ran RTL simulation and synthesis checks itself. Large jobs ran on a university cluster, operated by the human, and their logs were returned to the model, which diagnosed them and wrote the next step. The interaction resembles Chip-Chat~\cite{blocklove2023chipchat} with one decisive difference. There, an experienced hardware designer guided the model, whereas here the human knew nothing about chip design and could not have supplied architectural, flow, or closure decisions. The chip was built entirely through chat. The human relayed jobs and logs, set goals in plain language (for example, ``drive every violation to zero''), and approved destructive actions. The model proposed the engineering decisions.  Unlike fully autonomous systems~\cite{verkor2026dc}, the model never touched the cluster directly. Each physical-design iteration took hours, and the controls below were designed for this high-latency loop.

\subsection{Architecture and verification}
The model designed a complete transformer-inference NPU rather than an isolated array. Its RTL contains a systolic GEMM engine with a fused output pipeline (activation lookup, residual addition, requantization), a vector unit (RMSNorm, LayerNorm, softmax, RoPE, GeGLU), attention and KV-cache units, a decode path with a GEMV engine, a shared memory system built from SRAM macros, and an \texttt{npu\_top} wrapper with APB3 control, an AXI4 memory port, reset synchronization, and interrupts. Each processing element multiplies an INT8 activation by an INT4 weight. INT8 weights use two 4-bit planes on a pair of arrays, halving throughput. Clock gating is inserted from register enables. The SRAMs are generated macro models in the style of OpenROAD's \texttt{bsg\_fakeram} (black boxes with area, pins, estimated timing, and power, see \cref{app:sram}). Their timing is an estimate, which \cref{sec:eval,sec:limits} return to.

Functional correctness was established against integer reference models that the model also wrote. Every RTL change was required to keep a regression suite bit-exact. The suite covers one-layer and multi-layer Qwen3 decoding over multiple tokens, prefill for the $\pi_{0.5}$ robot policy, and a board-level test of \texttt{npu\_top}. Commit messages record this contract explicitly (``bit-exact, cycle count unchanged''), and performance-oriented changes report the new cycle baseline. Gate-level simulation of synthesized netlists was used to validate netlist function and to extract switching activity, and the Kepler formal checker~\cite{kepler} proved equivalence between the synthesized and final netlists of the GEMM block and of the cluster (\cref{sec:limits}). The correspondence between RTL and synthesized netlist rests on gate-level simulation and on reproducible resynthesis, not on a formal proof, and the complete top-level netlist was not checked. Beyond simulation, each RTL change had to pass an acceptance script. The project accumulated 49 such gate scripts.

The physical implementation in this paper covers the GEMM array (\texttt{npu\_array}), the part of the NPU that dominates area. The vector units, control, and memory system were synthesized on ASAP7 but are not part of the layout reported here. The die has no IO ring, its SRAMs are abstract macros (\cref{app:sram}), and the chip-level inputs and outputs are constrained as false paths, so IO timing is not analysed. We use ``chip'' for this layout in that sense.

\subsection{Hierarchical implementation}

\begin{table}[htbp]
\centering
\caption{Implementation hierarchy. Each level was frozen as a read-only release before the next level was started. Logic cells are the standard cells added at that level, excluding fill and tap cells and excluding the contents of its macros.}
\label{tab:hier}
\small
\begin{tabular}{@{}ccccc@{}}
\toprule
\textbf{Level} & \textbf{Contents} & \textbf{Size} & \textbf{Logic cells} & \textbf{Iterations} \\
\midrule
GEMM block & $16\times16\times8$ PEs, 151 SRAM macros & \SI{0.60}{mm^2} & \num{1653367} & 22 rounds + hold ECO \\
\rowline
Tile & GEMM block + inter-tile logic & \SI{0.83}{mm^2} & \num{74196} & $>$50 variants \\
\rowline
Pair (trial) & 2 tiles & -- & -- & 9 trials \\
\rowline
Cluster & 16 tiles + cluster logic & \SI{14.68}{mm^2} & \num{31530} & hold ECO + signoff \\
\rowline
Chip v1.0 & 8 clusters + top-level logic & \SI{125.2}{mm^2} & -- & timing-ECO rounds \\
\rowline
Chip v1.1 & v1.0 + slew ECOs & \SI{125.2}{mm^2} & \num{182998} & rounds 5--6, ER1--ER3 \\
\bottomrule
\end{tabular}
\end{table}

\begin{figure}[t]
\centering
\includegraphics[width=\textwidth]{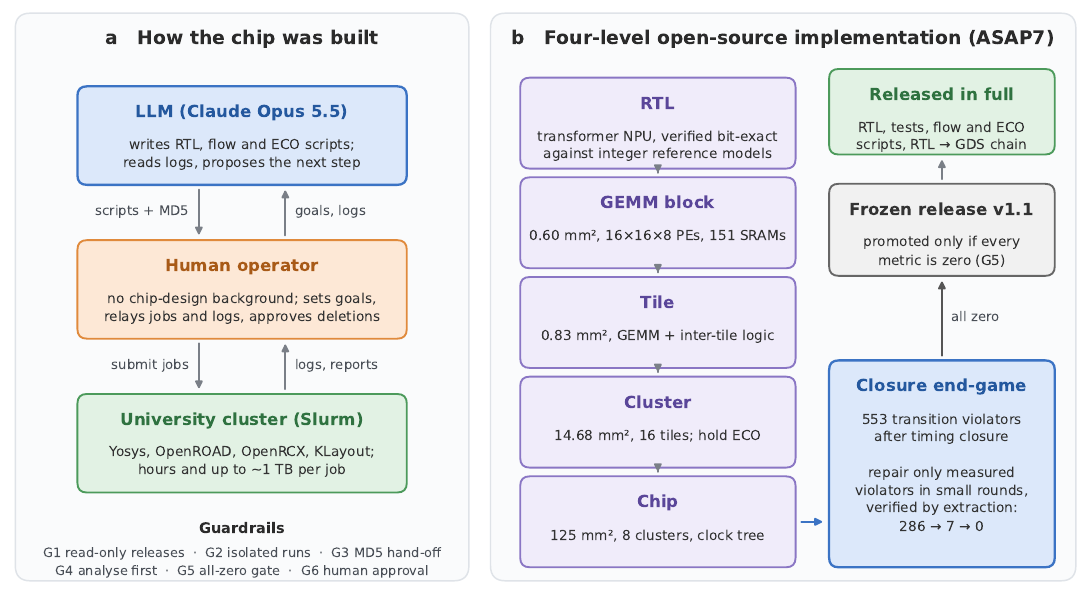}
\caption{(a) How the chip was built. The LLM wrote all code, the human relayed jobs and logs and approved destructive actions, and six guardrails, mostly enforced by scripts (\cref{sec:agents}), supported the flow. (b) The four-level open-source implementation. A release is promoted only when every closure metric is zero, otherwise a do-no-harm ECO runs on an isolated copy (\cref{sec:slew}).}
\label{fig:flow}
\end{figure}

\paragraph{GEMM block and tile.}
The innermost hard macro is the GEMM block (\texttt{gemm\_top5}, \SI{771}{\micro\metre} square). It has $16\times16$ processing elements in 8 slices with 151 SRAM macros and was implemented over 22 rounds of floorplan, clock-tree, and multi-corner repair changes, following the configuration of the OpenROAD-flow-scripts ASAP7 example that uses SRAM macros. The block was synthesized and placed against a \SI{1}{GHz} target, which it does not meet in the slow corner (its SS $f_{\max}$ is \SI{866}{MHz}, \cref{tab:corners}). At the chip's \SI{700}{MHz} it has positive slack. Its last step was a multi-corner hold ECO. Before it, the block had six hold violations in the fast corner (worst \SI{-24.6}{ps}). The ECO inserted 868 hold buffers with a \SI{20}{ps} margin, and after rerouting and extraction the block has zero hold violations in all three corners (worst hold slack \SI{+9.0}{ps} SS, \SI{+16.3}{ps} TT, \SI{+9.7}{ps} FF). A direct comparison of the final chip GDS with this ECO's output confirms that the chip contains exactly this version of the block. At the chip's \SI{700}{MHz} its setup slack is about \SI{+274}{ps} in the slow corner and \SI{+569}{ps} in the typical corner. This conversion adds the \SI{429}{ps} period difference and holds for its single-cycle register-to-register paths, not for its I/O paths, which are re-budgeted at the tile level. The tile (\SI{911.5}{\micro\metre} square) wraps one GEMM block with the logic that chains it to its neighbours. The tile is the unit of replication, and 128 copies make up the chip. \Cref{fig:levels} (\cref{app:impl}) shows both levels as they appear in the final GDS. The model produced more than 50 tile implementation variants, exploring floorplans, power-grid configurations, hold-fixing strategies, and buffering, and froze the thirteenth named version (\texttt{tilev13}). The more than 50 variants in \cref{tab:hier} include the sub-variants of these versions. The tile's abstract (LEF and Liberty timing views) is what the cluster sees.

\paragraph{Cluster.}
The cluster places 16 tile macros in a row with a small amount of cluster logic that feeds operands and collects results (\SI{3774}{\micro\metre^2} of logic in a \SI{14.68}{mm^2} macro. The tiles occupy 90.6\% of it). The model first validated the approach on a two-tile pair before building the cluster. \Cref{tab:cluster} (\cref{app:impl}) gives cluster timing by path group.

Three results at this level carry over to the rest of the paper. First, hold closure required a dedicated ECO. Before it, the cluster had 457 hold violations in the slow corner and \num{1273} in the fast corner (worst \SI{-183.6}{ps}). The ECO inserted \num{9639} hold buffers inside an incremental global-routing session and was accepted only after an explicit check that untouched nets kept their routing guides. In that check, 3,542 of \num{51052} pre-existing nets changed guides, within a bound set before the run. Because TritonRoute reroutes nearly all nets anyway (\cref{sec:slew}), guide preservation limits congestion change rather than freezing routes. This is the same do-no-harm principle that later closed the top level (\cref{sec:slew}). Second, the clock tree delivers clock to the 16 tiles with adjacent skew between \SI{-28}{ps} and \SI{+43}{ps}, inside a budget of \SI{-300}{ps} to \SI{+150}{ps}. Third, the cluster passes checks beyond timing, with zero max-transition and max-capacitance violations in both corners, zero router DRC and antenna violations, a fully connected power grid, and logic equivalence between the synthesized and final netlists (Kepler formal checker, no differences). An on-chip-variation sweep shows the cluster keeps non-negative setup slack up to 1.5\% derating in the slow corner and non-negative hold slack up to 1\% in the fast corner. These margins are small. Derates used for 7\,nm signoff are typically larger, so the \SI{700}{MHz} result should be read as closure under nominal corners, not under realistic variation.

\paragraph{Chip.}
The chip places 8 clusters with a column of top-level logic and clock distribution at the left edge and routing channels between rows (\cref{fig:die}). \Cref{tab:design} (\cref{app:impl}) summarizes the final database. Top-level integration and timing closure included several timing-ECO rounds and produced v1.0, which met setup and hold in both corners but left 553 max-transition violations. \Cref{sec:slew} describes how they were removed.

The macros occupy \SI{117.43}{mm^2} of the \SI{125.2}{mm^2} die. Concretely, the eight cluster rows (\SI{0.962}{mm} each) leave about \SI{0.34}{mm} of the \SI{8.04}{mm} die height for seven inter-row channels and the two edges, roughly \SI{38}{\micro\metre} each, and the logic column at the left edge is about \SI{0.32}{mm} wide. The remaining \SI{7.7}{mm^2} of channels holds the clock tree, all top-level logic (\SI{0.022}{mm^2} of logic cells plus \SI{0.018}{mm^2} of tap cells, together the \SI{0.04}{mm^2} by which placed area exceeds macro area), and 22.8 million fill cells, and this is where top-level closure is decided.

\paragraph{Timing constraints.} Every level is constrained at a \SI{1429}{ps} period (\SI{700}{MHz}), except the GEMM block, which was placed against \SI{1000}{ps}. No clock uncertainty is applied at any level. Block inputs and outputs are referenced to a virtual clock whose latency equals the measured clock insertion delay of the boundary registers (\SIrange{1300}{1400}{ps}). The input and output delays split each cross-boundary path between its two sides, I/O hold is a false path at block level because those paths become internal at the next level, and chip-level IO is a false path. Clock reconvergence pessimism removal is enabled in every analysis, including the derate sweeps of \cref{sec:ocv}.

\paragraph{Timing analysis.} Timing is evaluated on parasitics extracted by OpenRCX with the ASAP7 pattern rules (\SI{602}{s}, \SI{232}{MB} SPEF), never on unannotated timing. The gap justifies the rule. Before the SPEF is annotated, with no wire parasitics on the clock or data nets, OpenSTA reports \SI{+454.7}{ps} worst setup slack and \SI{-429.9}{ps} worst hold slack. After it is annotated, the values are \SI{+37.0}{ps} and \SI{+8.1}{ps}. The large hold shift is consistent with clock-net wire delay that is absent without parasitics. Setup is checked in the slow corner, hold in the fast corner, and the electrical limits (library maximum transition, maximum capacitance, maximum fanout) in the same extracted session.

\section{Closing Slew in the Top-Level Channels}
\label{sec:slew}

\begin{figure}[htbp]
\centering
\includegraphics[width=0.65\textwidth]{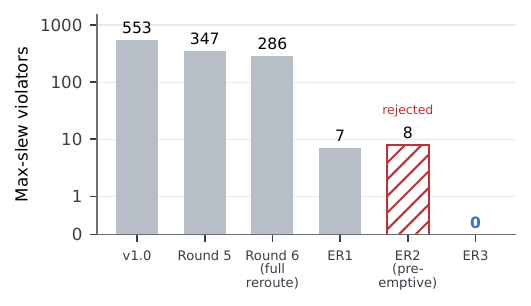}
\caption{Pins above the \SI{320}{ps} transition limit under RC extraction, by round (log scale). ER2 was rejected by the promotion gate. ER3 started from ER1.}
\label{fig:slew}
\end{figure}

Top-level ECO rounds are numbered in the order they were run. Rounds 1--4 closed setup and hold before v1.0 was frozen and are not analysed here. The first frozen release (v1.0) met setup and hold in both corners but had 553 pins above the \SI{320}{ps} ASAP7 library maximum transition $\slim$. Round 5 was the first repair. On the post-CTS database it buffered or upsized the drivers of the 499 nets carrying those pins and then re-implemented placement legalization and routing, which reduced the count to 347. Round 6 repeated the approach with two-step driver upsizing. \Cref{fig:slew} shows how the count evolved. \Cref{tab:rounds} details the final ECOs.

\paragraph{Anatomy of the tail.} The violators are not where intuition places them. In round 6, the 286 violating pins sat on 257 nets. Six of those nets are driven by a cluster macro and one by an IO pin. The other 250 are mostly short, single-load nets of \SIrange{100}{300}{\micro\metre} driven by small buffers and inverters (BUFx2--BUFx5, INVx1--INVx4) in the top-level logic next to each cluster. The overshoot is small but not negligible. There are 155 pins within \SI{25}{ps} of the limit, 75 within \SIrange{25}{50}{ps}, 45 within \SIrange{50}{100}{ps}, and 11 above \SI{100}{ps}. The worst pin had a transition of \SI{481}{ps}, \SI{161}{ps} over the limit. Sizing alone does not remove them. A read-only what-if that upsized all 310 drivers by two steps without rerouting reduced the round-5 count from 347 only to 156, and upsizing to the largest available cell still left 115, 12 of them new. We therefore turned to buffering, which requires routing changes.

\subsection{Problem formulation}
Let $s(p)$ be the extracted transition time at pin $p$ and $\slim$ the library limit. The violator set is $V = \{p : s(p) > \slim\}$, and for a margin $\varepsilon > 0$ we call
\begin{equation}
M_\varepsilon = \{\, p : \slim - \varepsilon < s(p) \le \slim \,\}
\end{equation}
the \emph{marginal population}. An ECO $E$ is a set of buffer insertions and driver resizings. It succeeds only if, after legalization, routing, and extraction, $V(E) = \emptyset$ and no other signoff metric regresses. Every edit adds cells that must be legalized and routed, so an edit can also change nets it does not target.

\subsection{Re-implementation replaced most violators with new ones}
Round 6 combined driver upsizing (310 swaps) with a complete reroute from the post-CTS database. It reduced the count from 347 to 286, but 271 of those 286 pins had \emph{not} violated in round 5. By net, 306 of the 321 round-5 violating nets were fixed and 242 new ones appeared. Before the reroute, only 113 of the 271 new violators (42\%) were within \SI{70}{ps} of the limit. 129 were between \SI{150}{ps} and \SI{250}{ps}, and 29 were below \SI{150}{ps}. Many pins therefore rose by well over \SI{70}{ps} in this round.

\begin{figure}[htbp]
\centering
\includegraphics[width=0.85\textwidth]{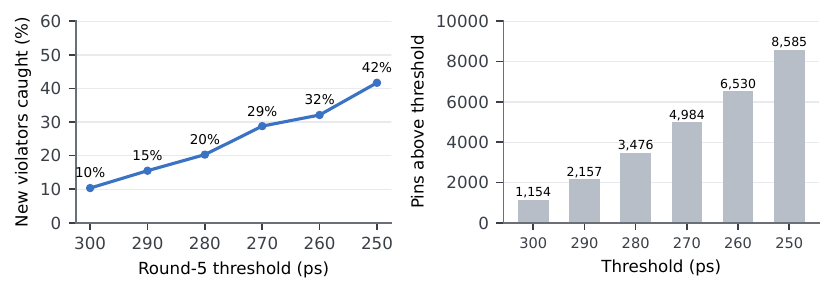}
\caption{What a pre-emptive threshold applied in round 5 would have achieved. The left panel shows the share of the 271 pins that newly violated after the round-6 reroute that the threshold would have caught. The right panel shows the number of pins above the same threshold in the round-6 routed design, used as a proxy for the repair work such a threshold implies (the corresponding round-5 counts were not recorded) ($\slim = \SI{320}{ps}$).}
\label{fig:newviol}
\end{figure}

Round 6 changed two things at once, driver sizing and routing, so the attribution needs care. Upsizing a driver raises the load on the net that drives it, which could itself push upstream pins over the limit. The read-only what-if separates part of this. Applying the same kind of two-step upsizing to the 310 drivers on the round-5 routes, without rerouting, reduced violators from 347 to 156 with no new ones, whereas sizing plus a full reroute ended at 286 with 271 new. Two-step sizing by itself therefore did not create new violators on fixed routes. The new ones appeared when the design was re-implemented.

Displacement of existing cells is an unlikely cause. Comparing the two routed databases cell by cell, round 6 resized the 310 drivers and added 147 cells, but only 41 of the \num{811819} existing cells moved, by at most \SI{0.27}{\micro\metre}. The remaining candidates are the added cells, new global-routing guides, and new detailed routes, and we did not separate them. Detailed rerouting alone is not a sufficient explanation, because ER1 below also changed the detailed routes of nearly every net and left only 7 violators.

A pre-emptive threshold would have been a poor predictor of these violators. A threshold of \SI{280}{ps} in round 5 would have caught only 55 of the 271 (20\%), and even \SI{250}{ps} only 113 (42\%), while the number of pins above \SI{250}{ps} in the routed design is \num{8585}.

\subsection{A pre-emptive round}
ER2 tried the natural countermeasure on the seven violators left by ER1: buffer every pin above \SI{300}{ps}, that is, within \SI{20}{ps} of the limit, so that pins near the limit could not drift over it. It selected 843 pins on 684 nets and inserted 682 cells, about a hundred times the edit of the alternative. The round ended with 8 violators, 3 of them created by the ECO itself, and was rejected by the promotion gate. It also left 5 of the original 7 violators unrepaired, because 112 of the 843 selected pins could not be resolved by the ECO script and were skipped, and a larger edit set raises the chance of such silent selection errors. ER2 improved worst setup slack to \SI{+61.4}{ps}. Because most of the remaining violators were pins the script failed to repair, and because we ran the round once, ER2 says little about pre-emptive margins as a strategy. We report it for completeness.

\subsection{Do-no-harm incremental ECO}
Since re-implementation created new violators, we moved to the smallest edit we could make. It aims only at pins that are measured to violate, keeps the rest of the design in place, and is judged only by extraction. \Cref{alg:eco} implements this. It starts from the routed database and wraps all edits in OpenROAD's incremental global routing, so unchanged nets keep their routing guides and congestion stays nearly constant. It repairs only $V$, the measured violators, with no margin. It promotes a result only if extracted signoff reports zero violations on every metric (G5). Rounds are repeated on the new violator set until it is empty. The script also logs cell displacement and a global-route estimate of the transition on edited nets before detailed routing, as inexpensive safeguards against gross errors. Neither safeguard rejected an edit in any round, and we make no claim for them.

\begin{algorithm}[htbp]
\caption{Do-no-harm incremental slew ECO (one round)}
\label{alg:eco}
\begin{algorithmic}[1]
\Require routed database $D$, extracted parasitics $S$
\State $V \gets \{p : s(p) > \slim \text{ under } S\}$ \Comment{measured violators only, no margin}
\State \texttt{global\_route -start\_incremental}
\State $L_0 \gets$ locations of all cells \Comment{logged as a safeguard}
\For{each net $n$ that drives a pin in $V$}
  \If{the driver is a macro or IO pin} insert $\lceil d/\SI{400}{\micro\metre}\rceil$ repeaters from the pin toward the load centroid, $d$ the distance between them
  \Else{} insert one buffer (two if the loads lie more than \SI{250}{\micro\metre} away) and upsize the driver by two drive strengths
  \EndIf
\EndFor
\State detailed placement (legalization); log displacement against $L_0$
\State \texttt{global\_route -end\_incremental}
\State detailed route; extract
\State \textbf{promote} only if all signoff metrics are zero; otherwise repeat on the new $V$
\end{algorithmic}
\end{algorithm}

\begin{table}[htbp]
\centering
\caption{Slew ECO rounds. Time covers legalization, incremental global route, detailed route, and extraction. DRC counts are TritonRoute violations at the first and last iteration. ``After'' is the extracted max-slew violator count.}
\label{tab:rounds}
\small\setlength{\tabcolsep}{4pt}
\begin{tabular}{@{}ccccccccc@{}}
\toprule
\textbf{Round} & \textbf{Start} & \textbf{Selection} & \textbf{Nets} & \textbf{Cells} & \textbf{DRC first$\to$last} & \textbf{After} & \textbf{Worst setup (SS)} & \textbf{Time} \\
\midrule
ER1 & 286 & measured violators & 257 & 257 & \num{7727}$\to$0 & 7 & \SI{+37.0}{ps} & 3.7\,h \\
\rowline
ER2 (rejected) & 7 & all pins $>$\SI{300}{ps} & 684 & 682 & \num{18027}$\to$0 & 8 & \SI{+61.4}{ps} & 4.1\,h \\
\rowline
ER3 & 7 & measured violators & 7 & 7 & 745$\to$0 & \textbf{0} & \SI{+37.0}{ps} & 3.9\,h \\
\bottomrule
\end{tabular}
\end{table}

\subsection{Outcome and analysis}
ER1 repaired the 286 measured violators of round 6 and left 7. As the replay of the round confirms, each of its 257 nets received exactly one buffer. The repeater rule, which measures $d$ from the driving pin to the loads, gave one repeater for each of the 7 macro- and IO-driven nets as well, so the cell count equals the net count in \cref{tab:rounds}. ER3 repaired those 7 with seven buffers and left none, after which every signoff metric was zero and the result was promoted. Both rounds edited only measured violators. ER1 differs from round 6 in more than one way. It inserted buffers as well as upsizing drivers, and it started from the routed database rather than the post-CTS one. We therefore cannot say which difference made it converge, and we did not run OpenROAD's own \texttt{repair\_design} with a slew margin as a baseline.

The first-iteration DRC count of detailed routing is a useful proxy for how much an ECO disturbs the layout. It was 745 for ER3, \num{7727} for ER1, and \num{18027} for ER2, tracking the number of cells inserted. All three rounds converge to zero DRC violations, but larger disturbances cost more router effort and expose more nets to geometric change.

One subtlety matters for anyone reproducing this. TritonRoute reroutes nearly every net regardless of the incremental global route. In ER1, \num{187177} of \num{187197} pre-existing nets changed geometry. What the incremental flow preserves is placement and most routing guides, not detailed routes. An ECO-aware detailed router that preserves untouched nets would make this method cheaper and more predictable still.

\section{Evaluation}\label{sec:eval}
\label{sec:results}

\subsection{Final result}

\Cref{tab:signoff} compares the two releases under identical constraints (byte-identical SDC) and extraction rules. v1.1 eliminates all 553 slew violations and holds every other metric at zero. The price is \SI{32.5}{ps} of setup slack. The remaining \SI{37.0}{ps} is 2.6\% of the clock period. The layout and its netlist, SDC, and SPEF are frozen under G1 with an MD5 manifest. Releases are compared on timing and electrical closure. The remaining signoff checks are listed in \cref{sec:limits}.

\begin{table}[htbp]
\centering
\caption{Top-level timing and electrical closure under OpenRCX parasitics at \SI{700}{MHz}.}
\label{tab:signoff}
\begin{tabular}{@{}ccc@{}}
\toprule
\textbf{Metric} & \textbf{v1.0} & \textbf{v1.1} \\
\midrule
Setup violations (SS / FF) & 0 / 0 & 0 / 0 \\
\rowline
Hold violations (SS / FF) & 0 / 0 & 0 / 0 \\
\rowline
Worst setup slack, SS & \SI{+69.5}{ps} & \SI{+37.0}{ps} \\
\rowline
Worst hold slack, FF & \SI{+8.3}{ps} & \SI{+8.1}{ps} \\
\rowline
Max-transition violations & 553 & \textbf{0} \\
\rowline
Max-capacitance / fanout violations & 0 / 0 & 0 / 0 \\
\rowline
Router DRC violations & 0 & 0 \\
\bottomrule
\end{tabular}
\end{table}

\paragraph{Corners.} \Cref{tab:corners} reports each level in the slow (SS), typical (TT), and fast (FF) corners. The chip closes at \SI{700}{MHz} in SS. Its maximum frequency is about \SI{718}{MHz} in SS and about \SI{889}{MHz} in TT, limited in both cases by top-level paths into the cluster macros, which depend on a clock trunk of more than 50 buffer stages that crosses the \SI{15.6}{mm} die.

\begin{table}[htbp]
\centering
\caption{Timing by level and corner at \SI{700}{MHz}. $f_{\max}$ is the frequency at which setup slack reaches zero. The GEMM block was placed against a \SI{1}{GHz} target, which it does not meet in SS. Its slack is converted to \SI{700}{MHz}. Setup is reported in all three corners and hold in FF. TT hold was not measured at the top level, and the tile was analysed in SS and FF only. Block-level setup rows are register-to-register. Block I/O paths are budgeted and closed at the next level. FF hold is from a uniform re-analysis of the frozen databases that includes paths into macro pins. The original block reports gave \SI{+9.7}{ps} (GEMM block) and \SI{+26.4}{ps} (cluster).}
\label{tab:corners}
\small
\begin{tabular}{@{}ccccccc@{}}
\toprule
 & \multicolumn{2}{c}{SS} & \multicolumn{2}{c}{TT} & FF \\
\cmidrule(lr){2-3}\cmidrule(lr){4-5}\cmidrule(lr){6-6}
Level & Setup (ps) & $f_{\max}$ & Setup (ps) & $f_{\max}$ & Hold (ps) \\
\midrule
GEMM block & $+274.2$ & \SI{866}{MHz} & $+569.2$ & \SI{1.16}{GHz} & $+8.1$ \\
\rowline
Tile & $+101.8$ & \SI{753}{MHz} & -- & -- & $+22.1$ \\
\rowline
Cluster & $+111.9$ & \SI{759}{MHz} & $+447.7$ & \SI{1.02}{GHz} & $+20.0$ \\
\rowline
Chip top level & $+37.0$ & \SI{718}{MHz} & $+304.2$ & \SI{889}{MHz} & $+8.1$ \\
\midrule
Whole chip & & \textbf{\SI{718}{MHz}} & & \textbf{\SI{889}{MHz}} & \\
\bottomrule
\end{tabular}
\end{table}

\subsection{Variation and memory sensitivity}
\label{sec:ocv}
The closed design has little margin against on-chip variation. We applied a uniform derate to every cell and net delay, early $(1-d)$ and late $(1+d)$, on clock and data paths alike, and recorded the derate at which the worst slack reaches zero (\cref{tab:ocv}). Hold fails first at every level, and at the top level at about $d = 0.4\%$. The top-level clock trunk of more than 50 buffer stages and the long clock paths into each macro turn small per-stage derates into tens of picoseconds of skew, against a nominal hold slack of \SI{+8.1}{ps}. Setup fails at the top level at about $d = 0.75\%$, but holds beyond $d = 3\%$ inside the tile and, at the chip's \SI{700}{MHz}, beyond $d = 5\%$ inside the GEMM block. Production flows use larger derates than these, so hold margin across the clock distribution is the first thing a tapeout would have to add.

The SRAM timing models are estimates (\cref{app:sram}), so we also scaled the SRAM clock-to-output delay in the GEMM block. Slowing it by 50\% reduces SS setup slack by only \SI{13.5}{ps}, because the slow-corner critical paths do not pass through the memories. Speeding it up is what matters. At 65\% of the modelled delay, SS hold slack inside the block drops from \SI{+9.0}{ps} to \SI{-0.7}{ps}. In FF, where hold is usually tightest, halving the delay lowers hold slack only from \SI{+8.1}{ps} to \SI{+6.7}{ps}. A real memory faster than the model by about a third would therefore require hold repair inside the block in SS.

\begin{table}[htbp]
\centering
\caption{Derate $d$ at which worst slack reaches zero, interpolated linearly between the nominal analysis ($d = 0$) and the swept values 0.5, 1, 1.5, 2, 3, and 5\%. Values below 0.5\% lie between the nominal point and the first swept point. Register-to-register paths. The GEMM block's setup is taken at \SI{700}{MHz}.}
\label{tab:ocv}
\small
\begin{tabular}{@{}cccc@{}}
\toprule
\textbf{Level} & \textbf{Setup, SS} & \textbf{Hold, SS} & \textbf{Hold, FF} \\
\midrule
GEMM block & $>5\%$ & 0.4\% & 0.8\% \\
\rowline
Tile & 3.2\% & 0.8\% & 2.4\% \\
\rowline
Cluster & 1.7\% & 4.1\% & 1.1\% \\
\rowline
Chip top level & 0.75\% & 0.8\% & 0.4\% \\
\bottomrule
\end{tabular}
\end{table}

\section{Making Closure Safe for an LLM-Driven Flow}
\label{sec:agents}
\label{sec:method}

Each closure iteration costs hours and hundreds of gigabytes, so an error in LLM-written flow code is expensive. The restraint that closed the design was enforced by rules, not by trust in the model.

\subsection{Guardrails}
We enforced six rules during the project, G5 only from v1.1 on. G1, G2, G3, and G5 are enforced by scripts. G4 is a working rule that every write step follows. G6 is a human decision.

\begin{enumerate}
\item[\textbf{G1}] \textbf{Read-only releases.} Every accepted result is copied into a frozen directory with file permissions removed and an MD5 manifest. No script may write there. The previous release remains intact if a later round fails.
\item[\textbf{G2}] \textbf{Isolated experiments.} Each ECO round runs on a private copy of the database in its own directory (\texttt{er}, \texttt{er2}, \texttt{er3}). The working tree changes only through an explicit promotion script.
\item[\textbf{G3}] \textbf{Checksummed hand-off.} Every script is delivered with its MD5 sum and executed only if the cluster copy matches. Patches to the RTL repository are applied exactly once as numbered commits.
\item[\textbf{G4}] \textbf{Analyse before acting.} Every write step is preceded by a read-only analysis job that reports what the step would change (for example, which pins violate and why), so decisions rest on measured data rather than on the model's expectations.
\item[\textbf{G5}] \textbf{All-zero promotion gate.} From the v1.1 ECO rounds on, a top-level result is promoted only if extracted-parasitic signoff reports zero violations on every metric. The gate is a script, not a judgement. It was introduced after v1.0, which was frozen with its 553 transition violators known and recorded.
\item[\textbf{G6}] \textbf{Human approval for destructive actions} (the one guardrail that is not a script). Deletions and overwrites outside an experiment directory are proposed as explicit file lists and executed only after the human approves them.
\end{enumerate}

\subsection{Observed failure modes}
\Cref{tab:failures} lists representative failures from the project. None of them reached a frozen release. Two observations stand out. Tool-version errors were frequent but cheap, consistent with the benchmark finding that Tcl interface mismatches dominate agent failures in physical design~\cite{deng2026rtl2gds}, because they fail fast and loudly. The dangerous failures were \emph{silent}. Examples are a report parser that extracted a number from a file path, and a violation count that was meaningless because the threshold used to select pins also changed what the tool reported. Both produced plausible-looking numbers. G4 and G5 exist because plausible numbers are the failure mode that review alone does not catch.

\begin{table}[htbp]
\centering
\caption{Representative failures of LLM-written flow code and the control that intercepted each.}
\label{tab:failures}
\small
\begin{tabularx}{\textwidth}{@{}c Y Y c@{}}
\toprule
\textbf{Class} & \textbf{Failure} & \textbf{Symptom} & \textbf{Caught by} \\
\midrule
Tool version & \texttt{clock format} unavailable in the container Tcl & job aborts at first timestamp & fast failure \\
\rowline
Tool version & \texttt{detailed\_route} rejects layer arguments (DRT-0509) & job aborts before routing & fast failure \\
\rowline
Resources & incremental session exceeds \SI{560}{GB} during legalization & out-of-memory kill at \SI{587}{GB} & fast failure \\
\rowline
Script scope & Tcl variable not declared \texttt{global} inside a procedure & wrong buffer name prefix & review (G3) \\
\rowline
Report parsing & antenna count parsed from digits in a file path & false ``3265 antenna violations'' & re-measurement (G4) \\
\rowline
Metric misuse & violation count taken with a relaxed reporting threshold & counts near the limit meaningless & re-measurement (G4) \\
\rowline
Strategy & uniform slew margin & 3 new violators created & promotion gate (G5) \\
\rowline
Process & job submitted twice; patch series applied twice & duplicate work, stale state & human check (G3) \\
\bottomrule
\end{tabularx}
\end{table}

\section{Discussion}

\paragraph{Closure is where AI-assisted design must be judged.} Generating RTL and running a flow once are now routine for capable agents. What separated a failing layout from a clean one in this project was a disciplined end-game of measuring before acting, editing minimally, and refusing any result that is not clean. These are properties of the \emph{process} around the model, and they transfer to autonomous settings directly. Repairing only measured violators and promoting only all-zero results are both machine-checkable rules that an autonomous agent can apply to its own edits.

\paragraph{Open-source tools at scale.} The open stack closes a macro-dominated 7\,nm-class design of this size, but at a price in memory and with a detailed router that does not preserve existing routes. Both shape how ECOs must be designed. Lower-memory incremental sessions and route-preserving ECO routing are the two tool improvements that would most reduce the cost of closure at this scale.

\subsection{Limitations and scope}
\label{sec:limits}
\paragraph{Signoff coverage.} Timing is analysed in the corners listed in \cref{tab:corners}. Top-level electrical rules (transition, capacitance, fanout) are checked under OpenRCX parasitics, and top-level physical rules by the DRC count that TritonRoute reports. A uniform on-chip-variation derate was swept at every level after the fact (\cref{sec:ocv}) and shows that hold margin is too thin for production derates. We have not yet run an independent DRC with a full ASAP7 rule deck, LVS, IR-drop or electromigration analysis of the power grid, or crosstalk analysis. The power estimate below (about 0.6--0.8\,W/mm$^2$) makes IR-drop analysis a priority. We therefore claim nominal timing closure and top-level electrical closure, not tapeout readiness.

\paragraph{Hierarchy and memories.} Each level is represented at the next by abstract views (LEF and Liberty timing models), so top-level slack, including the \SI{+8.1}{ps} hold slack, rests on the accuracy of those models. Inter-level budgets were set by the model and checked only at the level where they apply. The SRAMs are generated macro models (\cref{sec:rtl}) with Liberty and LEF views but no layout. The GDS therefore contains empty SRAM cells, which a tapeout would replace with compiler-generated memories. A direct inspection of the final GDS confirms that every other level contains full layout. The GEMM block alone holds 14.2 million shapes of its own and more than 50 million including its standard cells, while the seven SRAM cell types hold none. Their timing is an estimate and is not scaled across corners. Setup inside the GEMM block is insensitive to it, but hold fails if the real memories are about a third faster than modelled (\cref{sec:ocv}). Because closure is hierarchical and the 128 tiles are copies of one design, the design has about 1.94 million unique logic cells, 1.65 million of them in the GEMM block. Expanded over all copies, the chip has about 222 million logic cells, of which about 29 million are sequential, and \num{19328} SRAM macros. No single place-and-route run handled more than the 1.65 million cells of the GEMM block, so the expanded count is not comparable to a flat implementation of that size. Buffers and inverters make up about 85\% of the tile's own cells and 80\% of the cluster's, because these levels mainly carry signals between neighbouring blocks and receive hold-repair buffers.

\paragraph{Functional verification.} The RTL is verified bit-exactly against integer reference models, and the GEMM block's and the cluster's final netlists are formally equivalent to their synthesized netlists (Kepler~\cite{kepler}). Because the reference models were written by the same LLM, bit-exact agreement does not exclude a shared misunderstanding of, for example, quantization or rotary embedding. A comparison against an independent integer implementation (for example llama.cpp or PyTorch) on one Qwen3 layer is needed. We have not yet run equivalence checking or gate-level simulation on the complete top-level netlist.

\paragraph{Power.} A vectorless estimate with the tile power models gives \SIrange{9.5}{11.9}{W} per cluster at 10--20\% switching activity, about \SIrange{76}{96}{W} for the chip at \SI{700}{MHz}. Because the SRAM energy figures are also estimates and the activity is not workload-derived, we do not use this number for any claim.

\paragraph{Evidence base.} The ECO results come from one design and one run per strategy. The rounds differ in several variables at once, so they do not isolate a cause. Controlled comparisons and other designs are needed.

\paragraph{Technology and architecture.} ASAP7 is a predictive kit. The layout is a research artifact. ASAP7 is released under the BSD 3-Clause license, so the layout itself can be shared with attribution. The implemented block is the NPU's GEMM array. Vector units and control are outside this study. Architecture-level efficiency is modest (about \SI{448}{\micro\metre^2} per MAC and \SI{3.1}{TOPS/mm^2} at INT8$\times$INT4, both relative to the \SI{117.4}{mm^2} of cluster macros) because the array spends area on inter-tile chain registers, replicated weight storage, and partially filled SRAM macros. A successor design removes these.

\section{Conclusion}

A person with no chip-design background, working only through chat with an LLM, produced a \SI{125}{mm^2}, 262{,}144-MAC NPU array on ASAP7 with open-source tools. The result comprises an architecture and RTL verified bit-exactly against reference models, a four-level hierarchical implementation, and a final layout that meets setup at \SI{700}{MHz} in SS and TT and hold in FF, with zero top-level electrical-rule and router DRC violations under extracted parasitics. The decisive steps at every level were not more aggressive repair but more careful repair. These were guide-preserving hold fixing in the cluster and, at the top level, small rounds that repaired only measured violators, with the final result released only when extraction showed every metric at zero. The measurements also show what remains, since hold margin against on-chip variation is a fraction of a percent. The layout is not yet tapeout-ready, and the chip is not yet a competitive product. What it shows is that an AI-driven, open-source flow can now carry an accelerator-scale design through closure, and that closure discipline is the capability such flows must make reliable next.

\section*{Use of AI}
The RTL, scripts, and analyses described in this paper were produced by an LLM as part of the method under study. The manuscript was drafted with the same LLM and revised by the author, who takes responsibility for its content.

\bibliographystyle{IEEEtran}
\bibliography{refs}

\appendix
\section{SRAM macro model}
\label{app:sram}
The SRAMs are generated macro models in the style of OpenROAD's \texttt{bsg\_fakeram}. They are black boxes with area, pins, timing, and power, produced by a script the model wrote. The model is explicit and parameterized. It assumes a \SI{0.216}{\micro\metre} $\times$ \SI{0.125}{\micro\metre} bit cell (the order of an ASAP7 high-density 6T cell), column multiplexing chosen to keep the array near square, fixed decoder and column-periphery margins, and an access time $t_{cq} = 60 + 0.12\,r + 0.02\,c + 15\log_2 D$~ps for $r$ rows, $c$ columns, and depth $D$, with \SI{60}{ps} setup and \SI{10}{ps} hold. For the macros used here this gives $t_{cq}$ between \SI{216}{ps} and \SI{341}{ps}. The same values are used in every corner. These numbers are estimates, not characterized memories. \Cref{sec:limits} discusses what follows.

\section{Timing-driven RTL refinement}
After the functional RTL was complete, the model iterated on it using synthesis and trial placement as feedback, in two series of changes (F1 and F2, about 30 commits). Typical changes were register insertion at module boundaries, local replication of configuration and enable signals placed next to their users, splitting lookup tables and multipliers across pipeline stages, and replacing a global start signal with 23 regional copies. The record also shows the model revising its own hypotheses. A reset-distribution tree intended to reduce fanout made a $32\times32$ array \emph{slower} (\SI{423}{MHz} to \SI{287}{MHz}), which the model diagnosed as a wire-distance rather than a fanout problem and reverted. A later clean baseline (F2-a) deliberately dropped several earlier replication changes that brought no benefit under the updated flow.

\section{Implementation details}
\label{app:impl}
\begin{figure}[htbp]
\centering
\includegraphics[width=\textwidth]{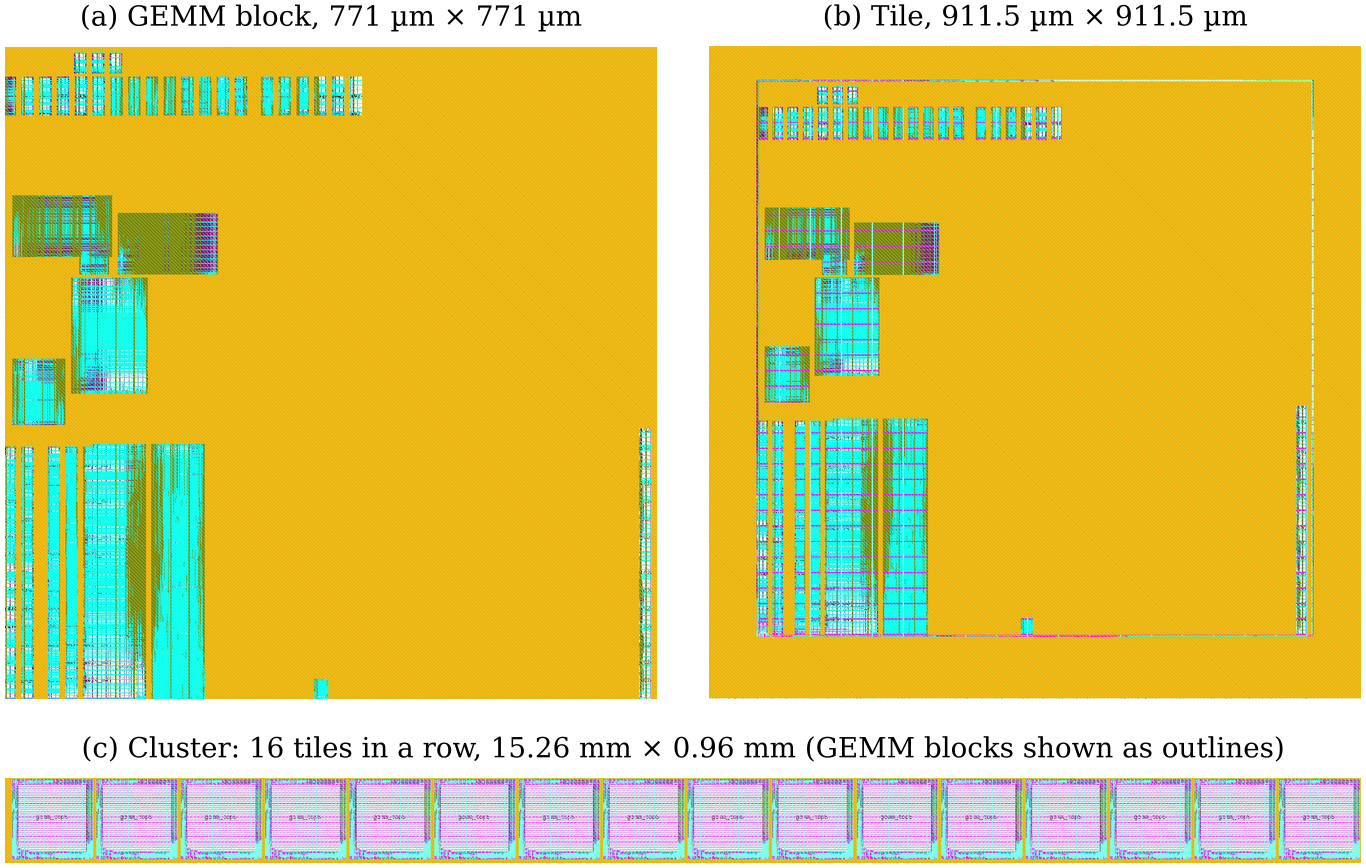}
\caption{Final layout of the three lower levels, rendered from the frozen chip GDS (the full chip is shown in \cref{fig:die}). (a) GEMM block. The rectangular regions, mostly along the left side and at the top left, with a narrow column at the right edge, are where the 151 SRAM macros are placed (the SRAM cells themselves contain no layout). The standard-cell area holds the processing elements. (b) Tile, with one GEMM block surrounded by the logic that chains it to neighbouring tiles. (c) Cluster of 16 tiles in a row.}
\label{fig:levels}
\end{figure}

\begin{table}[htbp]
\centering
\caption{Cluster signoff at \SI{700}{MHz} on extracted parasitics (worst slack per path group, ps). The first row is the worst over all register-to-register paths, including groups not listed. Its hold values come from a cluster-logic path.}
\label{tab:cluster}
\small
\begin{tabular}{@{}ccccc@{}}
\toprule
\textbf{Path group} & \textbf{Setup (SS)} & \textbf{Setup (FF)} & \textbf{Hold (SS)} & \textbf{Hold (FF)} \\
\midrule
All internal paths (worst of all groups) & 111.9 & 621.5 & 69.9 & 26.4 \\
\rowline
Tile $k \to k{+}1$ & 449.4 & 886.3 & 319.0 & 48.4 \\
\rowline
Tile $k{+}1 \to k$ & 111.9 & 621.5 & 516.0 & 245.7 \\
\rowline
Cluster logic $\to$ tile 0 & 662.0 & 1109.9 & 221.7 & 30.8 \\
\rowline
Tile 0 $\to$ cluster logic & 289.4 & 713.6 & 218.9 & 167.7 \\
\rowline
FIFO $\to$ cluster logic & 983.5 & 1213.8 & 147.7 & 64.6 \\
\bottomrule
\end{tabular}
\end{table}

\begin{table}[htbp]
\centering
\caption{Design summary (top level, final signoff database).}
\label{tab:design}
\begin{tabular}{@{}cc@{}}
\toprule
Technology & ASAP7 predictive 7\,nm FinFET~\cite{clark2016asap7} \\
\rowline
Clock & \SI{700}{MHz} (\SI{1429}{ps}) \\
\rowline
MAC units & \num{262144} (8 clusters $\times$ 16 tiles $\times$ \num{2048}) \\
\rowline
Peak throughput & \SI{367}{TOPS} (INT8$\times$INT4), \SI{183}{TOPS} (INT8$\times$INT8) \\
\rowline
Die size & \SI{15.58}{mm} $\times$ \SI{8.04}{mm} (\SI{125.2}{mm^2}) \\
\rowline
Placed area & \SI{117.47}{mm^2} (\SI{117.43}{mm^2} macros) \\
\rowline
Std-cell area in channels & \SI{0.04}{mm^2} of \SI{7.7}{mm^2} (logic and tap, excluding fill) \\
\rowline
Top-level channel area & about \SI{7.7}{mm^2} (die minus macros) \\
\rowline
Cluster macros & 8, \SI{117.43}{mm^2} in total \\
\rowline
Top-level logic cells & \num{182998}, of which \num{111987} are timing-repair buffers \\
\rowline
Clock buffers / inverters & \num{3844} / 460 \\
\rowline
Sequential cells (top level) & \num{30234} \\
\rowline
Fill / tap cells (top-level channels) & \num{22823408} / \num{629224} \\
\rowline
Top-level nets / vias & about \num{187000} / \num{1504305} \\
\rowline
Routing layers & M2--M9 \\
\bottomrule
\end{tabular}
\end{table}

\begin{figure}[htbp]
\centering
\includegraphics[width=0.55\textwidth]{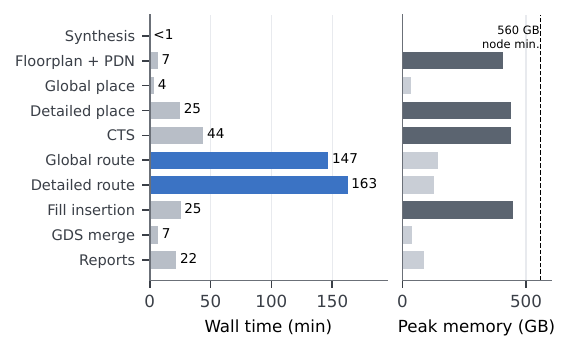}
\caption{Wall time and peak memory per top-level stage. Routing (blue) dominates time. Four stages exceed \SI{400}{GB}.}
\label{fig:runtime}
\end{figure}

\paragraph{Compute cost.} \Cref{fig:runtime} breaks down the top-level run. End to end it takes 7.4\,h of wall time, of which global and detailed routing account for 70\%. Memory, not time, is the binding resource. Floorplanning with power-grid generation, detailed placement, CTS, and fill insertion each peak above \SI{400}{GB}, so these four stages must run on large-memory nodes. Detailed routing is the only stage with substantial parallelism (6.1$\times$ CPU-to-wall ratio). Each ECO round adds 3.7--4.1\,h, of which detailed routing alone takes \num{10039}--\num{11269}\,s. The ECO script runs incremental global routing, legalization, and detailed routing in a single OpenROAD session, so memory accumulates. The session peaks near \SI{590}{GB} after legalization and near \SI{870}{GB} during detailed routing, against \SI{127}{GB} for the stand-alone detailed-routing stage of the main flow. On a shared cluster these figures, not tool quality, set the number of closure iterations a project can afford.

\end{document}